\documentclass[twocolumn]{aastex631}

\usepackage{color}

\usepackage{enumitem}
\usepackage{amsmath}
\usepackage{hyperref}

\newcommand{\be}{\begin{equation}}
\newcommand{\ee}{\end{equation}}

\newcommand{\lcdm}{\ensuremath{\Lambda\mathrm{CDM}}}

\providecommand{\sorthelp}[1]{}

\begin{document}

\title{Sharpening high-multipole Planck CMB E-mode constraints with noise-dependent pixel weighting}

\correspondingauthor{Graeme E. Addison}
\email{gaddison@jhu.edu}

\author[0000-0002-2147-2248]{Graeme~E.~Addison}
\affil{The William H. Miller III Department of Physics and Astronomy, Johns Hopkins University, 3400 N. Charles St., Baltimore, MD 21218-2686}

\shorttitle{Sharpening Planck E-mode constraints}
\shortauthors{G.~E.~Addison}

\begin{abstract}

\noindent
We reanalyze Planck 2018 polarization maps at 100, 143, and 217~GHz using a new `grouped weight' pseudo-$C_{\ell}$ (PCL) estimator featuring a series of weight maps that selectively down-weight noisier pixels in different multipole ranges. We obtain tighter CMB E-mode power spectrum (EE) constraints compared to the original Planck masks, with up to a factor of two variance reduction per bandpower at small angular scales, corresponding to around one year additional Planck/HFI observation time in equivalent noise reduction. This results in up to 22\% tighter \lcdm\ parameter uncertainties from the 143~GHz EE spectrum alone, and up to 12\% improvement from the full multifrequency EE likelihood, where the impact of the noise is mitigated through observations of largely the same sky area in different observing bands. Planck EE constraints on the phenomenological CMB lensing amplitude parameter, $A_L$, are tightened by 17\%. Our weighting strategy can improve constraints in other PCL-based analyses of CMB and large-scale structure data, particularly where the noise is anisotropic and the signal-to-noise ratio varies strongly with angular scale.

\end{abstract}
\keywords{\href{http://astrothesaurus.org/uat/322}{Cosmic microwave background radiation (322)}; \href{http://astrothesaurus.org/uat/1146}{Observational cosmology (1146)}}

\section{Introduction}
\label{sec:intro}

Measurements of arcminute-scale cosmic microwave background (CMB)  polarization anisotropies are providing increasingly powerful constraints on cosmological models \citep[e.g.,][]{rosenberg/gratton/efstathiou:2022,tristram/etal:2024,actdr6lcdm:2025,camphuis/etal:2026}. Unlike for the CMB temperature power spectrum (TT), the WMAP and Planck satellite missions do not provide cosmic variance limited measurements over a wide range of multipoles for E-mode polarization, due to the lower signal-to-noise ratio \citep{bennett/etal:2013,planck2016-l06}. While the instrumental demands are more stringent, precise measurements of the EE power spectrum offer a somewhat sharper view of the last scattering surface than TT, in principle yielding more cosmological return per mode measured \citep{galli/etal:2014}.

\cite{planck2016-l05} used the ``pseudo-$C_{\ell}$'' method \citep[PCL; e.g.,][]{hivon/etal:2002,alonso/etal:2019} to estimate power spectra on small scales (multipoles $\ell\geq30$). This is a fast, diagonal approximation that avoids the full inverse-covariance pixel weighting required by optimal estimators \citep[e.g.,][]{tegmark:1997,efstathiou:2004}. The official Planck results, and subsequent analyses by members of the Planck team, used uniform pixel weighting, rather than attempting to down-weight noisier pixels where the Planck scan coverage was sparser \citep{efstathiou/gratton:2021,rosenberg/gratton/efstathiou:2022,tristram/etal:2024}. This leaves some room for improvement in the power spectrum recovery, particularly in polarization\footnote{Note that the final nine-year WMAP analysis included optimal $C^{-1}$-weighting of the temperature maps \citep{smith2007,bennett/etal:2013}. This led to a reduction of up to around 17\% in the TT power spectrum variance \citep[Figure~31 of][]{bennett/etal:2013}, although this comparison was against a PCL weighting scheme that already downweighted noisy pixels on small scales.} \citep[Sect.~5.3 of][]{planck2016-l05}. 

In this work, we address this issue and sharpen the high-multipole Planck E-mode power spectrum measurements using more complicated but less suboptimal pixel weighting. Our main innovation is the use of different weight maps for the PCL estimator on different angular scales. This is necessary because of how strongly the signal-to-noise ratio varies with multipole.

We do not reanalyze the power spectrum at the largest angular scales ($\ell<30$) in this work, and do not provide a new constraint of the CMB optical depth, $\tau$. At low $\ell$ the Planck analyses already make use of optimal quadratic methods using maps with coarser pixel resolution \citep[e.g.,][]{planck2016-l05,pagano/etal:2020,debelsunce/etal:2021}, so our improved PCL estimator would offer no benefit.

An outline of this paper is as follows. In Section~\ref{sec:spectra} we review the PCL estimator and our improved pixel weights. In Section~\ref{sec:planckdata} we discuss building modified likelihoods using the public Planck data products. We show results including new cosmological constraints in Section~\ref{sec:results}, and conclude in Section~\ref{sec:conclusions}. We use the legacy Planck 2018 data products rather than those the more recent NPIPE/PR4 processing \citep{planck2020-LVII}. This is mainly to facilitate comparison to the Planck team's 2018 cosmological results, which we are able to precisely reproduce from the public data (Section~\ref{sec:results}).

\section{Spectra, covariances, and weighting}
\label{sec:spectra}

\subsection{Pseudo-power spectrum estimation}

We first describe how we obtain unbiased estimates of the E-mode power spectra using the standard PCL methodology \citep[e.g.,][]{kogut2003,efstathiou:2006}. This closely follows the Planck team's analyses \citep[e.g.,][]{planck2014-a13,planck2016-l05}. In Section~\ref{sec:weighting} we consider applying different weight maps to recover the power spectrum in different multipole ranges, but the mathematical machinery remains the same.

Given Stokes $Q$ and $U$ maps, and pixel weight or mask $w$, we define the $E$ and $B$-mode pseudo-harmonics as
\be
\begin{split}
\tilde{a}_{\ell m}^E=-\frac{1}{2}\sum_{p=0}^{N_{\rm pix}-1}&(Q_p+iU_p)w_p\,{_2}Y_{\ell m,p}^*\Omega_p\\+&(Q_p-iU_p)w_p\,{_{-2}}Y_{\ell m,p}^*\Omega_p\\
\tilde{a}_{\ell m}^B=\frac{i}{2}\sum_{p=0}^{N_{\rm pix}-1}&(Q_p+iU_p)w_p\,{_2}Y_{\ell m,p}^*\Omega_p\\-&(Q_p-iU_p)w_p\,{_{-2}}Y_{\ell m,p}^*\Omega_p,
\end{split}
\ee
where $p$ labels pixels, with $N_{\rm pix}=12N_{\rm side}^2$ for HEALPix\footnote{\url{http://healpix.sourceforge.net}} resolution parameter $N_{\rm side}$, the spin-weighted spherical harmonics are denoted $_sY_{\ell m,p}\equiv {_s}Y_{\ell m}(\theta_p,\phi_p)$ for a pixel at position $(\theta_p,\phi_p)$, and $\Omega_p=4\pi/N_{\rm pix}$ is the pixel solid angle.

Throughout this analysis we apply the same weight map to each $Q$/$U$ map pair. This was the choice used in the Planck analyses, and it greatly simplifies the calculations \citep{alonso:2025}, although it is suboptimal in the presence of asymmetry in the $QQ$ and $UU$ noise variance per pixel, or when there is $QU$ noise covariance. Both of these complications are present in the Planck data, however we found that accounting for them is unlikely to meaningfully improve results (Appendix~\ref{app:weights}).

We estimate polarization PCL using cross-spectra between maps $X$ and $Y$ as, for example,
\be
\tilde{C}_{\ell}^{EE,XY}=\frac{1}{2\ell+1}\sum_{m=-\ell}^{\ell}\frac{1}{2}\left(\tilde{a}_{\ell m}^{E,X}\tilde{a}_{\ell m}^{E,Y*}+\tilde{a}_{\ell m}^{E,X*}\tilde{a}_{\ell m}^{E,Y}\right),
\ee
where maps $X$ and $Y$ may be from different observing bands, and may have different weights. Following \cite{planck2016-l05}, we avoid using power spectra from the same half-mission (HM) observing period, even across different observing bands, and we adopt the convention that $\tilde{C}_{\ell}^{EE,XY}$ refers to using the HM1 $X$ map and HM2 $Y$ map, such that $\tilde{C}_{\ell}^{EE,XY}\neq\tilde{C}_{\ell}^{EE,YX}$ due to the different HM noise patterns.

The weighting couples power between multipoles and between $E$ and $B$ polarization. We recover an unbiased estimate of the (assumed statistically isotropic) sky power spectrum, $\hat{C}_{\ell}$, using a coupling matrix that accounts for these effects \citep[e.g., Appendix~A of][]{kogut2003}:
\be
  \left(
    \begin{array}{c}
      \hat{C}_{\ell}^{EE,XY} \\
      \hat{C}_{\ell}^{BB,XY} 
    \end{array}
  \right) = 
  \left(
    \begin{array}{cc}
    M_{\ell\ell'}^{EE,XY} & M_{\ell\ell'}^{EB,XY} \\
    M_{\ell\ell'}^{BE,XY} & M_{\ell\ell'}^{BB,XY} \\
    \end{array}
  \right)^{-1}
  \left(
    \begin{array}{c}
      \tilde{C}_{\ell'}^{EE,XY} \\
      \tilde{C}_{\ell'}^{BB,XY} 
    \end{array}
  \right),
\ee
where the power spectrum vectors here are to be understood as concatenated vectors of the EE and BB multipoles. The blocks of the coupling matrix depend on the weight maps and Wigner-3$j$ symbols, and are computed using the \texttt{pymaster}\footnote{\url{https://pypi.org/project/pymaster/}} code \citep{alonso/etal:2019}. We do not use the decoupled BB power spectra, although the BB pseudo-spectra are still needed to correctly decouple EE.

The power spectrum estimate $\hat{C}^{EE,XY}_{\ell}$ is finally corrected for the effects of the instrumental beams and pixel window function.

\subsection{Analytic power spectrum covariance and non-white noise modeling}
\label{sec:cov}

We follow the Planck team in using an analytic approximation for the bandpower covariance matrix that enters the likelihood evaluation. The full description is provided in Appendix~C.1 of \cite{planck2014-a13}. We also performed a simulation-based validation of the power spectrum and covariance calculations, described in Appendix~\ref{app:sims}.

The covariance between PCL estimates (before weight-decoupling) is
\be
\begin{split}
\textrm{Cov}&\left(\tilde{C}_{\ell_1}^{EE,AB},\tilde{C}_{\ell_2}^{EE,CD}\right)=\\&\left\langle\tilde{C}_{\ell_1}^{EE,AB}\tilde{C}_{\ell_2}^{EE,CD}\right\rangle-\left\langle\tilde{C}_{\ell_1}^{EE,AB}\right\rangle\left\langle\tilde{C}_{\ell_2}^{EE,CD}\right\rangle,
\end{split}
\label{eqn:cov}
\ee
with the first term on the right side comprising a four-point product of the $\tilde{a}_{\ell m}^E$. This is simplified into products of two-point expectations using Wick's theorem under the assumption of Gaussian signal and noise,
\be
\left\langle ABCD\right\rangle=\left\langle AB\right\rangle\left\langle CD\right\rangle+\left\langle AC\right\rangle\left\langle BD\right\rangle+\left\langle AD\right\rangle\left\langle BC\right\rangle.
\ee
The signal-signal, signal-noise, and noise-noise two-point pairings are handled separately, following Equation~C.7 of \cite{planck2014-a13}. 

For the signal, the underlying sky power spectrum is pulled out of the summations over $\ell$ and $m$ using the so-called Narrow-Kernel Approximation \citep[NKA; see, e.g.,][]{efstathiou:2006,nicola/etal:2021}. The signal terms also require a fiducial model for each of the power spectra being measured. For this we use the best-fit \lcdm-plus-foreground model actually fit to the Planck 2018 data and contained in the public Planck MCMC distribution, multiplied by the isotropized beam and pixel window functions \citep[eq.~C.1 of ][]{planck2014-a13}.

The noise in each map is modeled as a statistically isotropic Gaussian field modulated by the square root of the anisotropic pixel noise variance maps provided in the 2018 data release. We then make a heuristic correction to account for the measured non-white noise in the real data \citep[eq.~C.24 of][]{planck2014-a13}. The half-mission half-ring maps used in the Planck analysis are not publicly available, so we follow an approach similar to \cite{li/etal:2023}, directly modeling the observed noise power estimated by differencing HM auto and cross-power spectra, using a cubic spline model to characterize deviations from white noise. The agreement between cosmological constraints obtained with the Planck high-multipole EE likelihood and our reproduction indicates that our non-white noise treatment matches that of the Planck team sufficiently closely (Sect.~\ref{sec:resultslcdm}, below).

\subsection{Pixel weighting}
\label{sec:weighting}

\begin{figure*}
\centering
\includegraphics{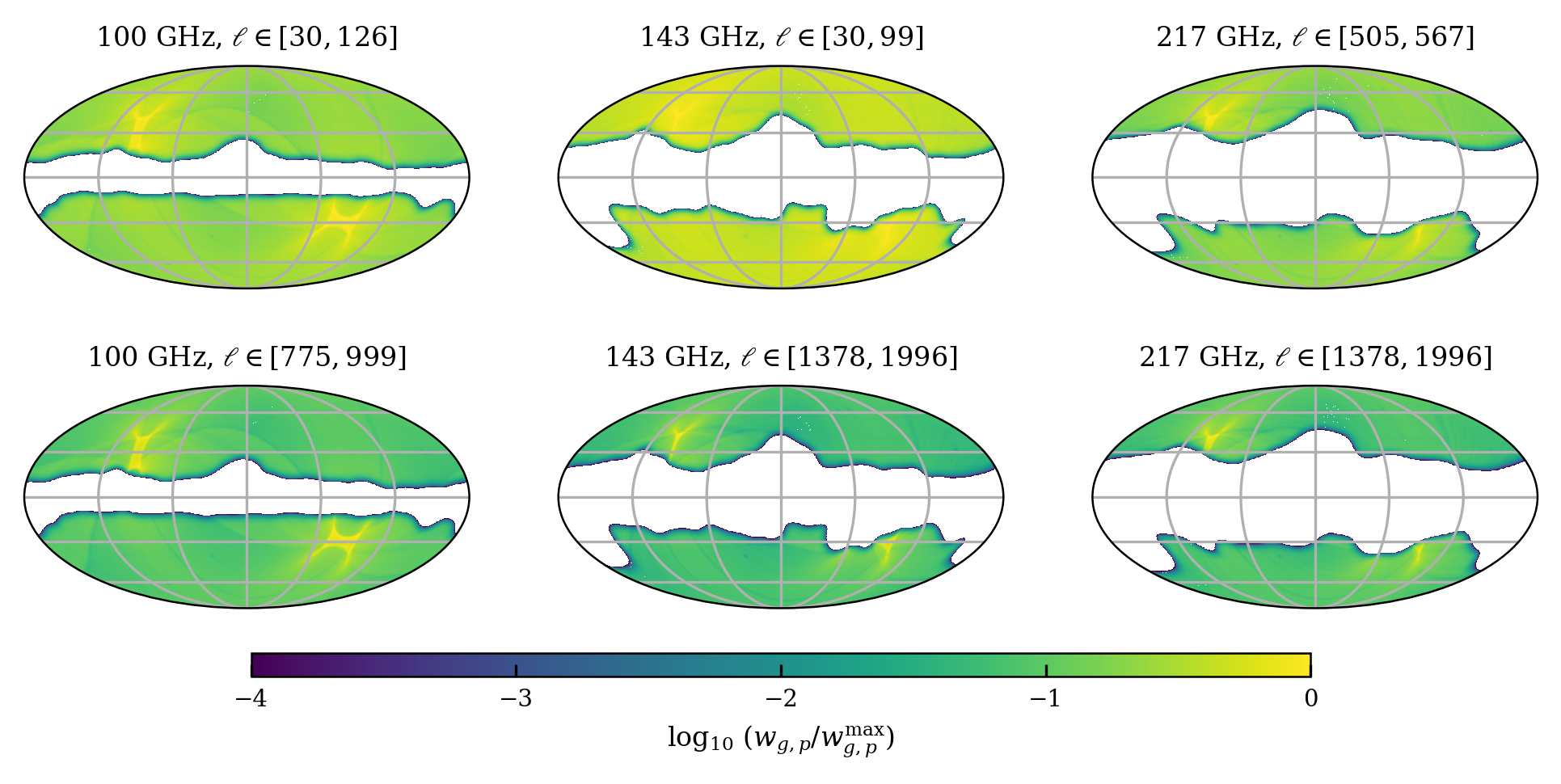}
\caption{A selection of ``grouped weight'' weight maps for low-multipole groups (top row) and high-multipole groups (bottom row) at 100, 143, and 217~GHz. The same weights are applied to the Stokes $Q$ and $U$ maps. Noisier pixels are given less weight and pixels near the ecliptic poles, where the Planck scan coverage was deepest, have most weight. The signal-to-noise ratio in the low-multipole groups is higher and the weights more uniform (eq.~\ref{eqn:weights} and Appendix~\ref{app:weights}). We show half-mission 1 (HM1) here, the HM2 weights are  similar. The noise-based weights are multiplied by the Planck 2018 Galactic masks, which remove more sky at higher frequencies. Pixels with zero weight in these masks are shown in white.}
\label{fig:mollview}
\end{figure*}

The original Planck masks for the high-multipole polarization analysis consist of apodized Galactic dust masks, plus a small number of additional `missing' pixels that were not observed in a given HM period for each band \citep[Sect.~3.2.2 and Fig.~30 of][]{planck2016-l05}. We do not investigate different dust masking here and construct noise-dependent weights that we multiply by the Planck masks.

Optimal CMB power spectrum estimators involve inverse-covariance weighting of the map vector through a matrix product of the form $(S+N)^{-1}d$  \citep{tegmark:1997}. PCL estimators approximate this through diagonal pixel weights. Assuming $N$ is diagonal, corresponding to uncorrelated pixel noise, PCL can be close to optimal if $S$ is also close to diagonal, meaning the signal is approximately white (i.e., constant in multipole). This does not immediately seem very helpful for measuring CMB temperature or E-mode spectra, since the signal varies strongly with angular scale, due, for example, to the acoustic oscillations, small-scale damping, and the instrument beam. Within a narrow multipole range, however, the variation of the signal is more modest, and this motivates our approach of using a series of different PCL weights for different multipole ranges, or groups, within which the signal power is more reasonably approximated as constant. 

For a scalar field (e.g., CMB temperature) and target multipole group $g$, a simple weight scheme would be\footnote{We use `multipole group' here rather than `multipole bin' to distinguish our scale-dependent weighting from the binning of the final power spectra that is done to reduce dimensionality \citep[Sect.~3.2.5 of][]{planck2016-l05}.}
\be
\label{eqn:weights}
w_{g,p}\propto(V_{\textrm{signal},g}+V_{\textrm{noise},p})^{-1},
\ee
where $V_{\textrm{noise},p}$ is the noise variance per pixel, and $V_{\textrm{signal},g}$ is the white-signal pixel variance that would match the expected (CMB-plus-foreground, beam convolved) signal power in group $g$, that is,
\be
V_{\textrm{signal},g}=\frac{\sum_{\ell\in g}(2\ell+1)C^{\textrm{signal}}_{\ell}}{\sum_{\ell\in g}(2\ell+1)}\frac{1}{\Omega_p}.
\ee

Given complications like the use of polarization maps, the significant non-white noise correction (particularly at 100~GHz), the use of HM cross-spectra rather than auto-spectra, and the asymmetry between noise levels in HM1 and HM2, we derive weights using a numerical procedure rather than Equation~\ref{eqn:weights}. More details are provided in Appendix~\ref{app:weights}.

Our final weighting scheme uses 10 multipole groups per band, and is constructed to minimize the HM1$\times$HM2 spectrum uncertainty within each group. We assume that the weights derived in this way for 100, 143, and 217 GHz separately are also close to optimal for the cross-frequency spectra. Using more than 10 groups per band gave diminishing statistical returns while adding significant computational cost for the covariance matrix (Appendix~\ref{app:weights}). We perform a separate numerical optimization to determine the multipole boundaries of the 10 groups for each band. For the purpose of constructing pixel weights we also smooth the raw Planck $QQ$ and $UU$ variance maps using a Gaussian with FWHM=$1.5^{\circ}$ to suppress small-scale power from sharp structures in the weight maps.

We show several of the pixel weight maps in Figure~\ref{fig:mollview}. Since we multiply by the original Planck masks, all pixels assigned zero weight in the Planck analysis are still assigned zero weight here. The weight is concentrated near the ecliptic poles, where the Planck scan coverage is deepest, particularly for multipole groups where the signal-to-noise ratio is low. Multipole groups with higher signal-to-noise have more evenly distributed weights, and the weighting approaches uniform in the noiseless limit.

\begin{figure}
\centering
\includegraphics{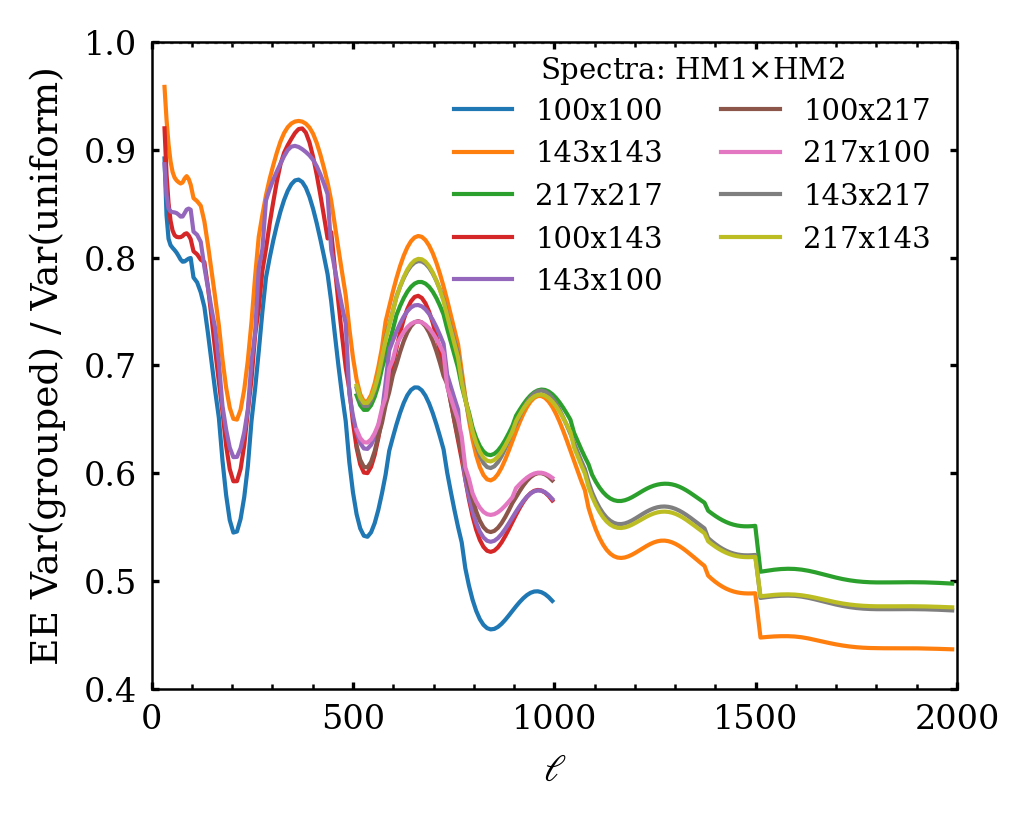}
\caption{Our grouped pixel weighting reduces EE power spectrum variance compared to the uniform weighting used in the Planck analyses. Variance ratios are computed using analytic covariance matrices (Sect.~\ref{sec:cov}). We show results for the Planck bandpower bins rather than individual multipoles, with the jump around $\ell$ of $1500$ reflecting a change in the bin width from $\Delta\ell=9$ to 17. The 217~GHz spectra are not used for cosmological analysis at $\ell<500$ and 100~GHz spectra are not used at $\ell>1000$.}
\label{fig:realcov}
\end{figure}

Figure~\ref{fig:realcov} shows the E-mode power spectrum variance ratio comparing the improved pixel weighting to the original Planck masks, computed using analytic covariance matrices described in Section~\ref{sec:cov}. Overall, we see the most improvement where the data are noisiest, up to around a factor of two difference in variance at high multipoles, although some degree of improvement is apparent at all angular scales.

The reduction in noise variance can be approximately recast as equivalent additional observing time. Assuming the pixel noise variance is inversely proportional to observation time, $t_{\rm obs}$, the power spectrum noise variance scales as $1/t_{\rm obs}^2$, and a factor two EE noise variance reduction then corresponds to a factor $\sqrt{2}\simeq1.4$ larger observing time, or roughly one additional year for Planck/HFI, given the 2.5~year observing time\footnote{The actual Planck/HFI observing time was limited by the supply of helium coolant \citep[e.g.,][]{planck2014-a01}.}.

\section{Constructing likelihoods from public Planck 2018 data}
\label{sec:planckdata}

To facilitate the use of our weighted E-mode spectra in cosmological parameter fitting we copy the Planck team's likelihood format, creating new directories with the \texttt{.clik} extension that contain modified power spectrum and covariance matrix files but otherwise the same files as the original release.

We compute weight-decoupled and beam-corrected HM cross-spectra from the 2018 public maps and ancillary products using \texttt{healpy} and \texttt{pymaster}, as described in Section~\ref{sec:spectra}. For each spectrum, we concatenate the results from the different weight groupings and apply the Planck binning matrix. The final multipole ranges match the Planck 2018 analysis (multipoles $30\leq\ell\leq999$ for 100~GHz, $30\leq\ell\leq1996$ for 143~GHz, and $505\leq\ell\leq1996$ for 217~GHz).

The bandpower covariance matrices saved in the \texttt{.clik} directories likewise share the format of the Planck 2018 E-mode matrices, consisting of 762 rows and columns covering the bandpower bins of the six EE spectra. To build the grouped-weighting matrix we computed all possible cross-blocks between spectra and weight groups, a total of 5253 blocks, compared to 45 for the uniform-weight case\footnote{There are nine HM1$\times$HM2 spectra from pairings of the three bands, and 45 independent blocks of the resulting $9\times9$ block covariance matrix.}. In practice many of these cross-blocks have entries close to zero because of non-overlapping multipoles ranges, but we opted to directly compute them all rather than attempting any faster approximation. The total compute time for the grouped-weight covariance was around 75~hours using 20 Intel 2.1~GHz CPUs.

Aside from the grouped pixel weighting, one change with respect to the Planck 2018 analysis is the masking of a small number of pixels that have poorly-conditioned or anomalous noise covariance entries in the public HM2 maps, on top of the missing pixels already flagged in the Planck analysis \citep[Sect.~2.2 of][]{planck2016-l06}. We removed 68, 34, and 23 pixels at 100, 143, and 217~GHz, respectively. These additional pixels were also identified by \cite{li/etal:2023} and \cite{addison/etal:2024}, and their removal has no significant cosmological impact (Sect.~\ref{sec:resultslcdm}).

\begin{figure*}
\centering
\includegraphics[width=\textwidth]{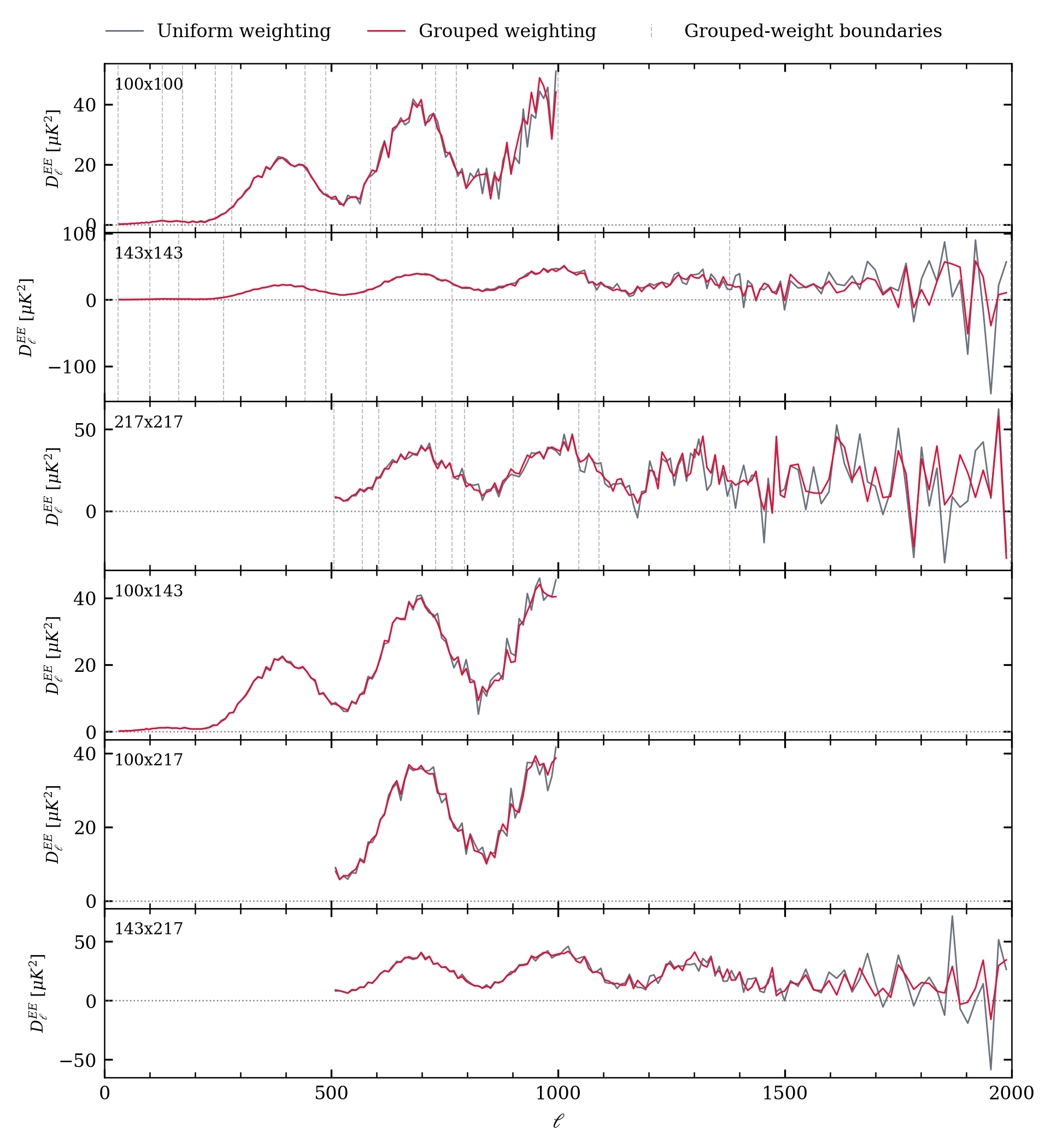}
\caption{Comparison of uniform-weight and grouped-weight EE power spectra computed from Planck 2018 polarization maps. The spectra are computed from half-mission cross-spectra, with mask decoupling and beam corrections applied, and binned with the Planck binning matrix. A residual, subdominant Galactic dust foreground is modeled in the likelihood (Sect.~\ref{sec:dust}), and not removed here. The cross-frequency spectra are co-added across the half-mission pairings, as described in the text. Our uniform-weight bandpowers here match those in the public Planck likelihood, agreeing to 2\% of the Planck statistical uncertainty on average, and to 12\% at worst. The grouped-weight spectra follow the uniform-weight spectra closely at lower multipoles, where the signal-to-noise ratio is higher, and show less overall scatter at higher multipoles, where the data are noisier, as expected. Dashed vertical lines indicate the group boundaries for the 100, 143, and 217~GHz maps in the top three panels.}
\label{fig:spectra}
\end{figure*}

Figure~\ref{fig:spectra} shows a comparison of the six EE power spectra as they appear in the cosmological likelihood, for both the original uniform weighting and the new multipole group weighting. The uniform-weight bandpowers agree with the published Planck spectra to within a small fraction of the statistical uncertainty and produce effectively indistinguishable cosmological constraints (Sect.~\ref{sec:results} and Table~\ref{tab:lcdm}, below). The spectra with the improved grouped weighting are in overall agreement but show less scatter at higher multipoles, where the relative noise contribution (and therefore potential improvement over uniform weighting) is larger.

\subsection{Systematic effects}
\label{sec:systematics}

Since our goal is to investigate the pixel weights we largely retain other aspects of the Planck 2018 analysis. In addition to the sky masks already mentioned, we use the same temperature-to-polarization leakage correction templates, and apply the same treatment of polarization efficiency and calibration parameters, as in the Planck 2018 likelihood\footnote{Note that other analyses of the Planck data have used somewhat different treatments for the polarization data calibration \citep[e.g.,][]{efstathiou/gratton:2021}.} \citep[Sect.~3.3.4 of][]{planck2016-l05}.

%\vspace{-1.5cm}

\subsection{Residual Galactic dust modeling}
\label{sec:dust}

\begin{figure*}[t]
\centering
\includegraphics[width=0.97\textwidth]{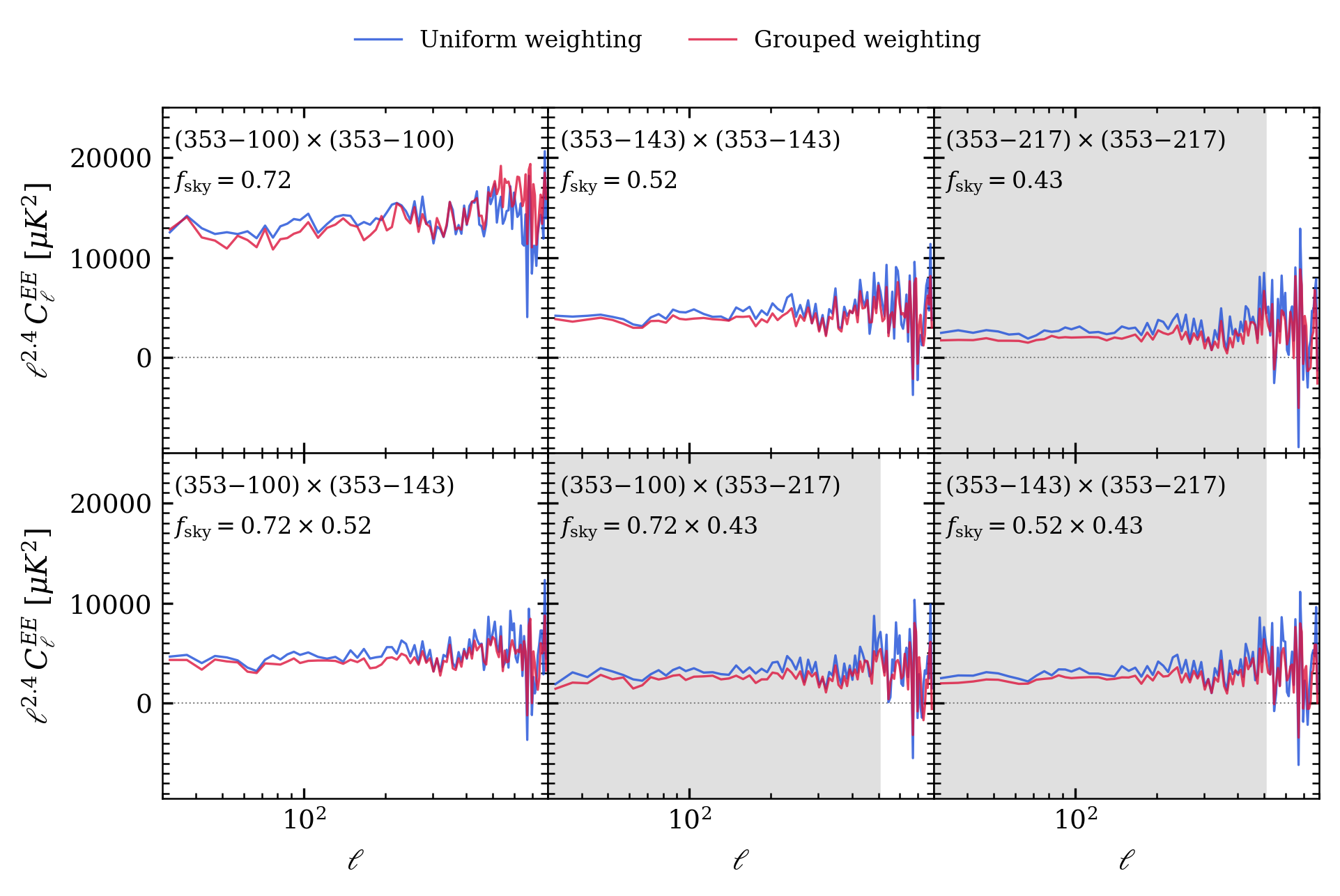}
\caption{Comparison of dust spectra between the uniform and grouped pixel weighting, using the Planck likelihood multipole binning. To remove the CMB and isolate dust we take differences between the 353~GHz and lower frequency maps on the public sky masks  (see text). The 100~GHz mask admits the most sky, and 217~GHz the least, and this drives the overall dust level. The y-axes are scaled so that spectra following $C_{\ell}\propto\ell^{-2.4}$ appear flat. While the grouped pixel weights were based on noise variance, upweighting the regions close to the ecliptic poles (Fig.~\ref{fig:mollview}) does also impact the anisotropic dust signal, reducing dust power by up to around 20\% at large angular scales for 100 and 143~GHz. We checked that allowing a 30\% variation in dust power relative to the Planck baseline, as well as freedom in the power-law index in multipole, does not significantly impact the cosmological constraints (Sect.~\ref{sec:resultsdust}). Note that $\ell<500$ is not used at 217~GHz (gray regions).}
\label{fig:dust}
\end{figure*}

One concern from combining multipole ranges computed using different spatial weights is the impact on anisotropic Galactic dust power. We therefore performed an empirical check of the consistency of the polarized Galactic dust power between the uniform and grouped weightings. To cancel CMB fluctuations and better isolate the dust signal we took differences between the 353~GHz Planck polarization maps and those at the lower HFI frequencies, and computed HM1$\times$HM2 cross-spectra of the differences (e.g., correlate 353HM1-minus-143HM1 with 353HM2-minus-143HM2). We constructed these differences in harmonic rather than pixel space to more easily account for the different beams, similar to the ``spectrum-based cleaning'' approach described in Sections~7 and 8 of \cite{efstathiou/gratton:2021}, although the goal there was removal of dust rather than CMB.

\begin{table*}[htbp]
\centering
\caption{\lcdm\ parameter posterior means and 68\% intervals for different high-multipole EE likelihoods plus the Planck 2018 low-multipole EE likelihood, showing constraints tightening from the grouped pixel weighting presented in this work.}
\label{tab:lcdm}
\begin{tabular}{lccccc}
\hline
Parameter & Planck 2018 EE & Uniform weight & Grouped weight & 143-only uniform & 143-only grouped \\
& & (our reproduction) & & & \\
\hline
$\Omega_b h^2$     & $0.0240 \pm 0.0012$        & $0.0239 \pm 0.0012$        & $0.0240 \pm 0.0011$       & $0.0281 \pm 0.0022$        & $0.0263 \pm 0.0017$ \\
$\Omega_c h^2$     & $0.1158 \pm 0.0046$        & $0.1158 \pm 0.0046$        & $0.1153 \pm 0.0043$        & $0.1056^{+0.0057}_{-0.0067}$ & $0.1076 \pm 0.0055$ \\
$100\,\theta_{MC}$ & $1.03999 \pm 0.00089$      & $1.03992 \pm 0.00089$      & $1.03978 \pm 0.00078$      & $1.0420 \pm 0.0015$        & $1.0404 \pm 0.0011$ \\
$\tau$             & $0.0527 \pm 0.0090$        & $0.0523 \pm 0.0089$        & $0.0522 \pm 0.0088$        & $0.062 \pm 0.011$          & $0.058 \pm 0.010$ \\
$\ln(10^{10} A_s)$ & $3.052 \pm 0.022$          & $3.052 \pm 0.022$          & $3.050 \pm 0.021$          & $3.095 \pm 0.031$          & $3.068 \pm 0.027$ \\
$n_s$              & $0.980 \pm 0.015$          & $0.979 \pm 0.014$          & $0.976 \pm 0.013$          & $1.042^{+0.024}_{-0.028}$  & $1.018 \pm 0.020$ \\
\hline
$H_0\ [\mathrm{km\,s^{-1}\,Mpc^{-1}}]$ & $69.9 \pm 2.7$ & $69.9 \pm 2.7$ & $70.0 \pm 2.5$ & $78.2 \pm 4.6$ & $75.2 \pm 3.7$ \\
$\Omega_m$         & $0.289^{+0.026}_{-0.033}$  & $0.289^{+0.026}_{-0.033}$  & $0.287^{+0.024}_{-0.030}$  & $0.223^{+0.026}_{-0.038}$  & $0.240^{+0.025}_{-0.034}$ \\
$\sigma_8$         & $0.796 \pm 0.018$          & $0.796^{+0.019}_{-0.017}$  & $0.792 \pm 0.018$          & $0.772 \pm 0.029$          & $0.770 \pm 0.025$ \\
\hline
Best-fit $\chi^2$, low-$\ell$&395.6&395.7&395.6&395.7&395.6\\
Best-fit $\chi^2$, high-$\ell$&739.0&728.0&757.1&146.5&154.9\\
\hline
\end{tabular}
\end{table*}

Figure~\ref{fig:dust} shows PCL estimates from these CMB-free spectra for both the uniform pixel weighting with the original Planck masks and our new grouped weighting scheme. The y-axis power is scaled by $\ell^{2.4}$ so that spectra matching the $C_{\ell}^{EE,\textrm{dust}}\propto\ell^{-2.4}$ relation adopted in the Planck 2018 analysis appear flat \citep[Sect.~3.3.2 of][]{planck2016-l05}.

Since the 353 GHz maps dominate the difference, the variation from panel to panel in Figure~\ref{fig:dust} is mostly from the masks, with the 100~GHz mask admitting more sky (and more Galactic dust) than at 143 or 217~GHz. At low multipoles, where the dust is most important relative to the CMB, the grouped weighting reduces the dust power, by up to around 20\% for 100 and 143~GHz, and around 30\% for 217~GHz, although the spectra involving 217~GHz are only used for $\ell>500$ in the likelihood. We do not see evidence for a deviation in the overall spectrum shape, or of discontinuities or jumps that could have occurred when joining together multipole groups with different weights. We therefore retain the Planck 2018 dust model as the baseline in our analysis, however we did also investigate allowing more freedom in the dust amplitude and multipole slope, and found that this did not meaningfully impact the cosmological constraints in the multifrequency fit (Sect.~\ref{sec:resultsdust}, below).

\section{Results}
\label{sec:results}

\subsection{Results for the \lcdm\ model}
\label{sec:resultslcdm}

\subsubsection{Posterior parameter constraints}

Figure~\ref{fig:mcmc_lcdm} and Table~\ref{tab:lcdm} show parameter constraints for the flat \lcdm\ model, with the sum of neutrino masses fixed to 0.06~eV. We run MCMC chains using the \texttt{cobaya} package, with convergence criteria matching the Planck 2018 release (between-chain to within-chain variation $R-1<0.01$). In all cases we include the published $\ell<30$ Planck 2018 EE likelihood \citep[Sect.~2.2 of][]{planck2016-l05}, which primarily provides an optical depth constraint and breaks the $A_s-\tau$ degeneracy.

Our likelihood with uniform pixel weighting reproduces the Planck 2018 results to better than $0.08$ times the original uncertainty for each parameter, confirming that differences in our power spectrum and covariance calculations have minimal impact on the final results.

The grouped weight column of Table~\ref{tab:lcdm} is the main result of this paper and shows constraints tightening by around 10\% over uniform weighting, with most improvement for $\theta_{MC}$ and $n_s$ (12\% each), and somewhat less for $\Omega_bh^2$ (10\%) and $\Omega_ch^2$ (6\%). The optical depth constraint is driven by the low-multipole likelihood and minimally impacted by the high-multipole weighting, with the shift from 0.0089 to 0.0088 in Table~\ref{tab:lcdm} largely a rounding artifact. The shifts in mean values from the grouped weighting are small, at most 0.2 times the original uncertainty for $n_s$.

The relative improvement in \lcdm\ parameter precision is larger when using the 143~GHz EE spectrum alone compared to the full multifrequency case. These results are reported in Table~\ref{tab:lcdm}, with uncertainties tightening by up to 22\% for $\Omega_bh^2$, $100\theta_{MC}$, and $n_s$. We chose the 143~GHz spectrum here because it is the single spectrum spanning the full multipole range of $30\leq\ell\leq1996$. In the multifrequency case, the extra observations of largely the same sky area at different bands already somewhat mitigate the impact of the instrumental noise uncertainty that our grouped weighting helps to reduce. Fisher forecasts with a Gaussian prior on $\tau$ provide a good match to the 143~GHz-only and multifrequency MCMC cosmological parameter precision for both the uniform and grouped weighting, confirming that the changes in precision are in line with statistical expectations given the Planck constraining power.

\subsubsection{Goodness-of-fit comparison}
\label{sec:resultslcdmchi2}

The grouped-weight EE likelihoods produce higher best-fit $\chi^2$ values than the uniform-weight likelihoods, by 29.1 and 8.4 in the multifrequency and 143-only cases, respectively. Simulations show that these differences fall within the expected scatter arising from the significant re-weighting of the map pixels in a similar test (Appendix~\ref{app:sims}). We therefore do not interpret them as indicating any problem in the grouped weighting.

Our uniform-weight $\chi^2$ is also lower than the published Planck result by 11. This difference is sensitive to the unavoidable differences in non-white noise correction in the covariance (Sect.~\ref{sec:cov}), which minimally impact the parameter posteriors, the quantities of cosmological interest. The multifrequency high-multipole $\chi^2$ values in Table~\ref{tab:lcdm} are individually consistent with statistical expectations (probability-to-exceed -- PTE -- of 0.49--0.77, counting five model parameters with $\tau$ and the Planck calibration externally constrained). The PTE for the 143-only fits is high in both cases -- 0.995 and 0.982 for uniform and grouped weighting. If this was indicative of a systematic underestimation of uncertainties in the covariance we would expect it to show up more dramatically in the multifrequency case, which is not the case. There is also nothing anomalous about the 143-only goodness of fit in the simulation tests (Appendix~\ref{app:sims}). Finally, the Planck 2018 likelihood 143-only fit (not shown in the Table) also produces a high PTE of 0.991. We therefore regard the high PTE (low $\chi^2$) for 143-only as arising from either statistical fluctuations or some low-level mismatch in the Planck noise model.

\subsubsection{Parameter shifts and the Hubble constant}

Table~\ref{tab:lcdm} shows shifts in parameter means between the multifrequency and 143-only fits, with 143~GHz alone preferring higher $\Omega_bh^2$, $n_s$, and $H_0$, for example. The grouped weighting pulls all fitted 143-only parameters towards the multifrequency results. We assessed the remaining difference between the grouped-weight 143-only and multifrequency results by comparing the shift in posterior means with the quantity $\sqrt{\sigma^2_{143}-\sigma^2_{\rm all}}$, the difference-of-covariance test that \cite{planck2016-l06} used to check data subset consistency. For individual parameters, this test shows differences in $n_s$ and $\Omega_ch^2$ at the $2.6\sigma$ and $2.3\sigma$ level, with smaller changes of $1.8\sigma$ for $\Omega_bh^2$ and $0.7\sigma$ for $100\theta_{MC}$. However, these shifts are correlated, and a multivariate comparison suggests the differences overall are not so surprising. Considering five dimensions \citep[replacing $A_s$ and $\tau$ with the combination $A_se^{-2\tau}$, as suggested by][]{planck2016-LI}, we find that the difference of covariances is not positive definite due to a parameter combination that is not meaningfully tightened in the multivariate fit. This combination receives contributions from $\Omega_ch^2$ and $\Omega_bh^2$, with some weaker dependence on $A_se^{-2\tau}$ and $n_s$. Projecting out this mode yields a $\chi^2$ of 7.2 for 4 degrees of freedom for the consistency of the parameter shifts with zero, or around a $1.5\sigma$ overall difference.

The EE $H_0$ values in Table~\ref{tab:lcdm} are all higher than the \lcdm\ constraint of $67.4\pm0.5$~km~s$^{-1}$~Mpc$^{-1}$ obtained from combining all the Planck 2018 temperature, polarization, and lensing data \citep{planck2016-l06}. As pointed out by \cite{addison:2021}, the EE-only spectra from Planck, ACTPol, and SPTpol in combination yield $68.7\pm1.3$~km~s$^{-1}$~Mpc$^{-1}$, despite all individually preferring higher values. Joint fits including more recent ACT DR6 and SPT-3G data have similarly produced lower values \citep[e.g.,][]{actdr6lcdm:2025,ge/etal:2025}. Additionally, analyses of the PR4 Planck polarization maps, with lower noise than PR3, yield EE-only constraints of $67.1\pm1.7$ and $68.5\pm1.9$~km~s$^{-1}$~Mpc$^{-1}$ \citep{rosenberg/gratton/efstathiou:2022,tristram/etal:2021}. In light of these results, we caution against interpreting the high $H_0$ values in Table~\ref{tab:lcdm} as connecting to some explanation for the Hubble tension \citep[e.g.,][]{h0dn:2026}, although it will be interesting to see how EE-only constraints evolve with future experiments.

\begin{figure*}
\centering
\includegraphics{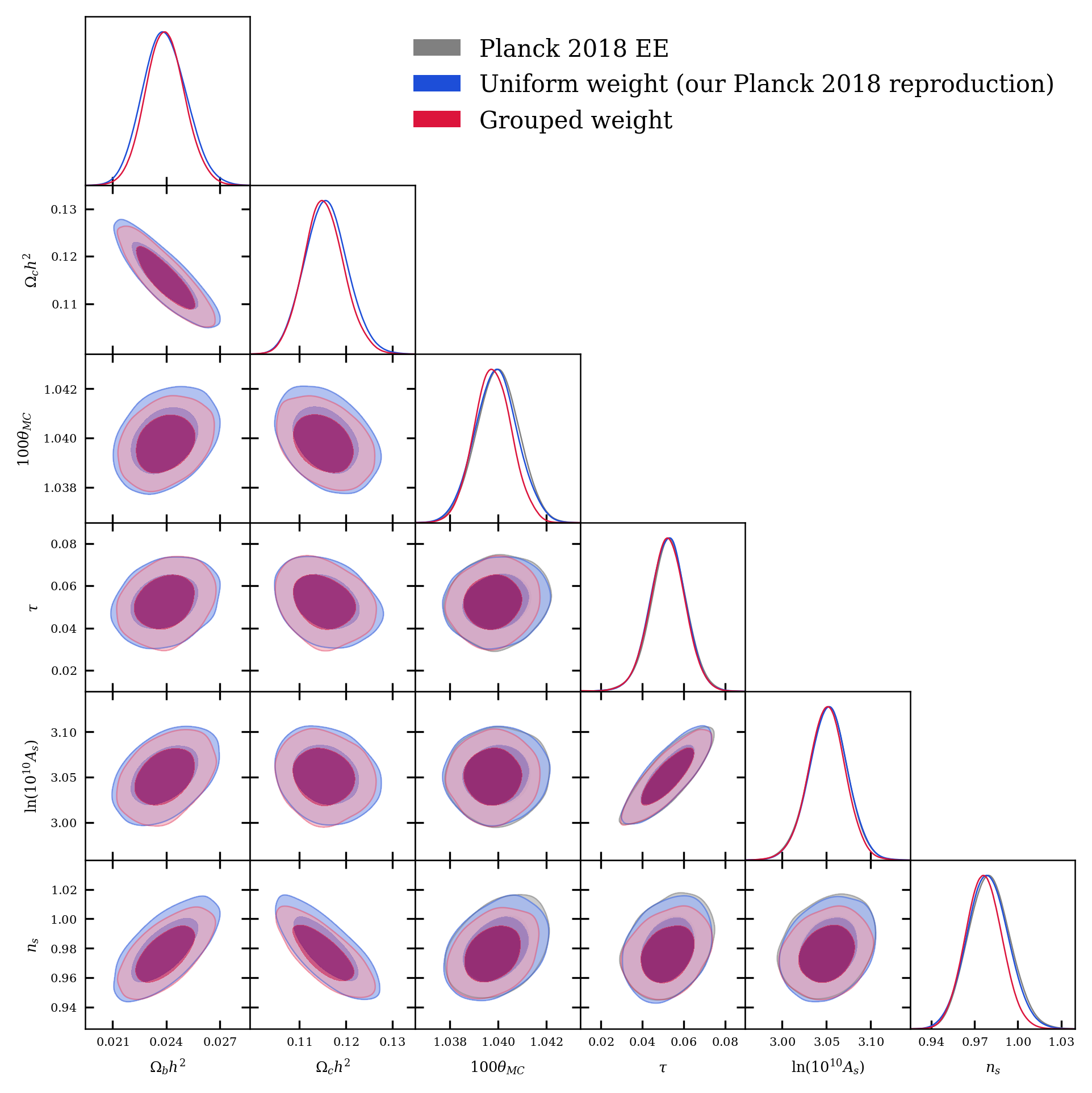}
\caption{\lcdm\ parameter constraints from fits to Planck 2018 EE power spectra. The contours contain 68 and 95\% of the chain samples. Our likelihood built with uniform pixel weighting reproduces the Planck 2018 constraints to $<0.08\sigma$. Our grouped weight likelihood selectively down-weights noisier pixels (Sect.~\ref{sec:weighting}) and tightens constraints, for example disfavoring higher values of $n_s$, with improvement also visible for $\Omega_bh^2$, $\Omega_ch^2$, and $\theta_{MC}$. The optical depth, $\tau$, is largely constrained by the Planck 2018 low-multipole EE likelihood that is common to all the fits.}
\label{fig:mcmc_lcdm}
\end{figure*}

\subsection{Results for the \lcdm$+A_L$ model}

\begin{table}
\centering
\caption{\lcdm+$A_L$ parameter posterior means and 68\% intervals from uniform and grouped-weight Planck EE likelihoods plus the Planck 2018 low-multipole EE likelihood.}
\label{tab:alens}
\begin{tabular}{lcc}
\hline
Parameter & Uniform weight & Grouped weight \\
\hline
$A_L$              & $1.32^{+0.25}_{-0.28}$       & $1.19^{+0.20}_{-0.23}$ \\
$\Omega_b h^2$     & $0.0244^{+0.0012}_{-0.0014}$ & $0.0244 \pm 0.0012$ \\
$\Omega_c h^2$     & $0.1137 \pm 0.0047$          & $0.1135 \pm 0.0045$ \\
$100\,\theta_{MC}$ & $1.03998 \pm 0.00089$        & $1.03986 \pm 0.00078$ \\
$\tau$             & $0.0531 \pm 0.0093$          & $0.0524^{+0.0092}_{-0.0083}$ \\
$\ln(10^{10}A_s)$  & $3.056 \pm 0.023$            & $3.051 \pm 0.022$ \\
$n_s$              & $0.987 \pm 0.016$            & $0.982 \pm 0.014$ \\
\hline
$H_0\, [\mathrm{km\,s^{-1}Mpc^{-1}}]$ & $71.1 \pm 2.9$ & $71.1 \pm 2.7$ \\
$\Omega_m$         & $0.276^{+0.026}_{-0.032}$    & $0.276^{+0.024}_{-0.030}$ \\
$\sigma_8$         & $0.789 \pm 0.019$            & $0.785 \pm 0.019$ \\
\hline
Best-fit $\chi^2$, low-$\ell$&395.6&395.6\\
Best-fit $\chi^2$, high-$\ell$&726.6&756.5\\
\hline
\end{tabular}
\end{table}

The sharper EE spectrum precision from the grouped weighting at high multipoles yields somewhat larger improvement for parameters that are more sensitive to the higher order peaks. We illustrate this by allowing the phenomenological lensing amplitude parameter, $A_L$, to vary alongside the \lcdm\ parameters \citep{calabrese/etal:2008}. Results from the uniform and grouped weightings are reported in Table~\ref{tab:alens}. The $A_L$ constraint tightens by 17\%, and the mean shifts down by around half the uncertainty. Based on the difference-of-covariance test described above, the shift is compatible with the improvement in constraining power at the $0.9\sigma$ level. 

The Planck TT data showed a roughly $2.5\sigma$ preference for $A_L>1$ through the 2018 release \citep[e.g.,][]{planck2014-a13,addison/etal:2016,planck2016-l06,efstathiou/gratton:2021}, although this was reduced in the `HiLLiPoP' analysis of NPIPE/PR4 \citep{tristram/etal:2021}. The TE and EE spectra from Planck, ACT, and SPT analyses produce $A_L$ constraints consistent with unity within $1-1.5\sigma$ \citep[e.g.,][]{planck2016-l06,henning/etal:2018,aiola/etal:2020,rosenberg/gratton/efstathiou:2022,tristram/etal:2021}. Our grouped-weight Planck EE result $A_L=1.19^{+0.20}_{-0.23}$ is consistent with this picture, albeit with a large uncertainty. 

\subsection{Results from varying the Galactic dust modeling}
\label{sec:resultsdust}

\begin{figure*}
\centering
\includegraphics[width=\textwidth]{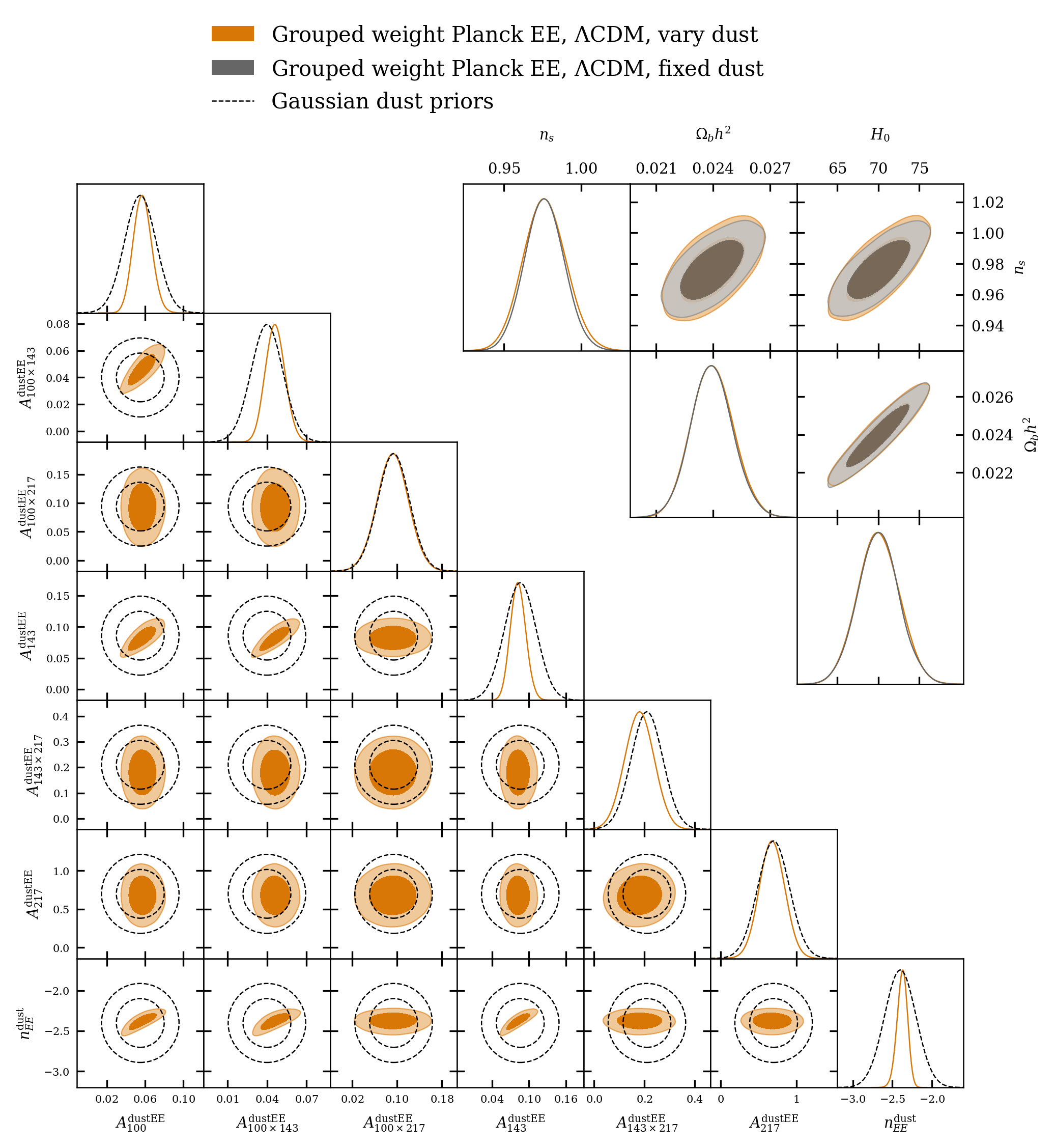}
\caption{Results from allowing dust amplitudes and power-law slope parameter to vary in the grouped weight fits, rather than being held fixed to the Planck 2018 values. The triangle in the upper right illustrates the small impact on cosmological parameters from allowing this freedom in the dust model. We adopt Gaussian priors with 30\% widths for the dust amplitudes, motivated by the empirical difference in dust power levels from the comparison in Figure~\ref{fig:dust}. The data provide tighter constraints than the priors, except for 217~GHz where the low multipoles with most sensitivity to the dust ($\ell<500$) are not included in the likelihood. The posteriors remain in agreement with the priors in all cases.}
\label{fig:mcmc_dust}
\end{figure*}

Figure~\ref{fig:mcmc_dust} show posterior constraints from a fit allowing the EE Galactic dust parameters to vary alongside the \lcdm\ parameters, rather than being held fixed to the Planck 2018 values. We adopted Gaussian amplitude priors centered at the Planck values for each spectrum \citep[Table~15 of][]{planck2016-l05}, with 30\% fractional widths, and a Gaussian prior at $\gamma=-2.4\pm0.2$ for the slope ($C_{\ell}^{EE}\propto\ell^{\gamma}$, shared across frequencies, see Sect.~\ref{sec:dust} and Figure~\ref{fig:dust}).

The data provide tighter constraints on the dust amplitudes over the priors for spectra that do not include 217~GHz, where the multipoles with most dust sensitivity at $\ell<500$ are discarded, and also constrain the power-law slope more precisely. The posterior constraints are consistent with the priors and none of the cosmological parameters are significantly shifted by allowing the extra dust foreground freedom, with at most 9\% larger uncertainty in the case of $n_s$. The impact of varying the dust parameters in this way is similarly minor in the \lcdm+$A_L$ model. While Figure~\ref{fig:dust} shows that the grouped-weight and uniform-weight dust spectra do differ at the tens of percent level, this test shows that this level of difference has minimal impact on the cosmological constraints.

\section{Conclusions}
\label{sec:conclusions}

We present a reanalysis of the Planck 2018 HFI polarization maps, computing E-mode angular power spectra using a ``grouped weight'' PCL estimator featuring a series of multipole-dependent pixel weights to increase the signal-to-noise ratio (Fig.~\ref{fig:mollview}). We achieve reductions in the power spectrum variance by up to around a factor of two at high multipoles for the Planck EE spectra, assessed using analytic bandpower covariance matrices validated on simulations (Figs.~\ref{fig:realcov}, \ref{fig:spectra}). This leads to sharper precision in the \lcdm\ parameters in fits to the Planck EE data alone (Table~\ref{tab:lcdm}, Fig.~\ref{fig:mcmc_lcdm}), particularly $\theta_{MC}$ and $n_s$ (12\% smaller uncertainty). The improvement is larger for the CMB lensing amplitude parameter, $A_L$, at 17\% (Table~\ref{tab:alens}). We found that the anisotropic weighting did make a difference to the residual (unmasked) Galactic dust power (Fig.~\ref{fig:dust}), but not at a level that meaningfully impacted cosmology in the multifrequency fitting (Sect.~\ref{sec:resultsdust}, Fig.~\ref{fig:mcmc_dust}).

Our analysis demonstrates the potential for improvement over uniform-weight PCL in situations where the noise is anisotropic and contributes significantly to the error budget relative to cosmic or sample variance. We recommend this strategy for future Planck E-mode analyses, including of the NPIPE/PR4 maps, and expect a comparable improvement over the existing CamSpec and HiLLiPoP likelihoods \citep{rosenberg/gratton/efstathiou:2022,tristram/etal:2024}.

The grouped weighting scheme, with pixel weights derived under the approximation that the signal is constant with angular scale within a narrow multipole range, may be valuable for analysis of other CMB or large-scale structure data sets. Additionally, the approximation for the power spectrum variance described in Appendix~\ref{app:weights} provides a fast method to gauge the potential improvement from alternative pixel weighting, without having to commit to the full, computationally expensive analysis.\\

Code to reproduce the results in this work from public Planck data products, as well as output files, including new EE likelihood modules for use in cosmological fitting, are available in a Zenodo repository \citep{addisoncode:2026}.

\begin{acknowledgements}

I would like to thank various members of the Planck Collaboration for helpful discussions about the Planck data and data analysis over many years, including Karim Benabed, Erminia Calabrese, Jo Dunkley, Silvia Galli, and Eric Hivon. I am also grateful to Chuck Bennett, Mark Halpern, Gary Hinshaw, and Janet Weiland, for discussions relating to this project and suggestions for figures, and to David Alonso and Kendrick Smith for conversations about pixel weighting. This research was supported in part by NASA ROSES/ADAP grants 80NSSC23K0475 and 80NSSC25K7518. We acknowledge the use of the Planck Legacy Archive. Planck is an ESA science mission with instruments and contributions directly funded by ESA Member States, NASA, and Canada. Some of the results in this paper have been derived using the HEALPix \citep{gorski2005} package.

We acknowledge the use of Anthropic's Claude Code AI for writing and running code used in this work, preparing the files and drafting documentation for the Zenodo repository, as well as discussions about the analysis and comments on the manuscript. The author is responsible for the scientific ideas, interpretation of results, and manuscript writing. We also acknowledge the use of the software packages \texttt{Astropy} \citep{astropy2022}, \texttt{CAMB} \citep{lewis2000camb}, \texttt{clik} (\url{https://github.com/benabed/clik}), \texttt{cobaya} \citep{torrado2021cobaya}, \texttt{GetDist} \citep{lewis2019getdist}, \texttt{healpy} \citep{zonca2019healpy}, \texttt{Matplotlib} \citep{hunter2007matplotlib}, \texttt{NaMaster} \citep{alonso2019namaster}, \texttt{NumPy} \citep{harris2020numpy}, and \texttt{SciPy} \citep{virtanen2020scipy}.

\end{acknowledgements}

\bibliography{cosmology,Planck_bib,software}

\appendix

\section{Determining near-optimal grouped pixel weights}
\label{app:weights}

In this Appendix we describe the procedure used to estimate multipole-grouped pixel weights for the Planck 2018 polarization maps. Since the PCL estimator corrects for the pixel weights and produces unbiased power spectra, the issue here is the extent to which we can reduce the variance of the estimator relative to the uniform-weight case.

\begin{figure*}
\centering
\includegraphics[width=\textwidth]{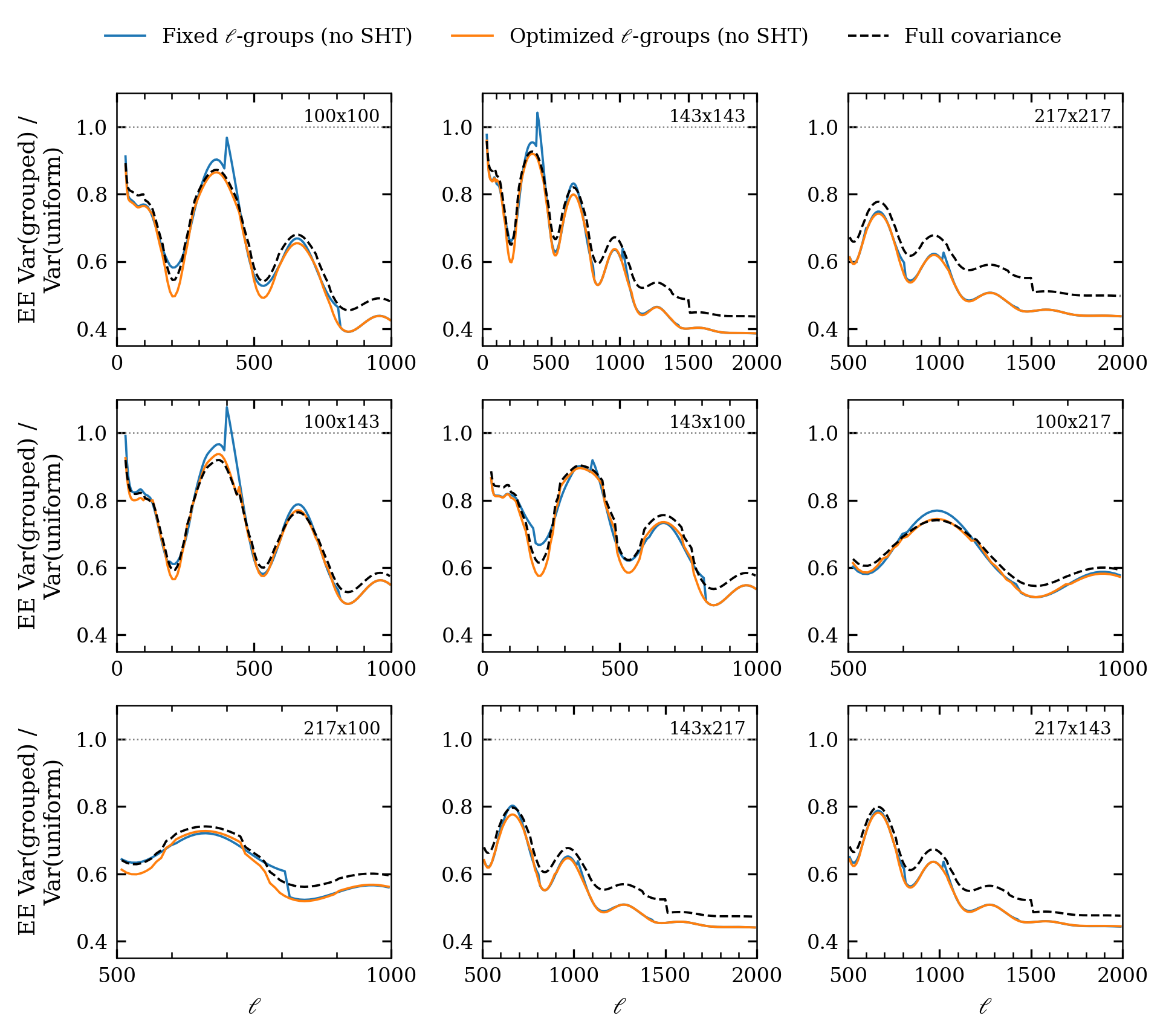}
\caption{Comparison of predicted improvement in E-mode power spectrum variance relative to uniform pixel weights. We show approximate results with fixed multipole groups (10 groups, $\Delta\ell\approx200$), and with the group boundaries optimized along with the weights. The latter reduces variance while eliminating several ``spikes'' near the fixed group boundaries. The full covariance calculation using the optimized multipole group weight maps shows the same overall shape with multipole, but indicates that the approximate calculation is somewhat optimistic. We assume the approximations still produce near-optimal weights, but rely on the full covariance calculation for constructing the cosmological likelihood and deriving parameter constraints. Note that the jump in the dashed lines around $\ell=1500$ corresponds to a change in the Planck bandpower bin width. While this impacts both numerator and denominator of the variance ratio, the effect is not identical because of different coupling between nearby multipoles. It is not present in the approximate variance calculations because these neglect mode-coupling and operate only at the pixel level with no spherical harmonic transforms (SHT).}
\label{fig:cov_approx}
\end{figure*}

We make a series of time-saving approximations in deriving the weights, bypassing expensive recomputation of the full power spectrum covariance matrix (Sect.~\ref{sec:cov}) for each configurations. When we computed the covariance matrix for the final weight configuration we found that the approximations predicted a tightening of the power spectrum uncertainties over uniform pixel weighting that was optimistic relative to the full matrix calculation, likely due to neglecting complications like mode coupling (Fig.~\ref{fig:cov_approx}). We assume that the approximate scheme does a reasonable job of finding a close-to-optimal configuration, but rely on the full calculation for deriving the actual covariance that enters the likelihood code.

We derive weights under the approximation that the signal component is constant for each bandpower group (Sect.~\ref{sec:weighting}). The power spectrum estimator and its variance can then be computed without any spherical harmonic transforms or mode coupling, entirely in pixel space. For a scalar temperature field, the cross-correlation between maps $X$ and $Y$ is
\be
\tilde{C}^{XY,\textrm{pix}}_{g,p} = \sum_p w_{g,p}^X w_{g,p}^Y T^X_{g,p} T^Y_{g,p},
\ee
where $\left\langle T^X_{g,p} T^Y_{g,q}\right\rangle=\delta_{pq}V_{\textrm{signal},g}^{XY}$
and
\be
\textrm{Var}\left(\tilde{C}^{XY,\textrm{pix}}_{g,p}\right)=\sum_p \left(w_{g,p}^X\right)^2 \left(w_{g,p}^Y\right)^2 \left[\left(V_{\textrm{signal},g}^{XY}\right)^2 + \left(V_{\textrm{signal},g}^{XX}+V_{\textrm{noise},p}^{XX}\right)\left(V_{\textrm{signal},g}^{YY}+V_{\textrm{noise},p}^{YY}\right)\right].
\ee 
 For E-mode polarization measurements this picture is complicated by several factors. The polarization data are the two Stokes maps, $Q$ and $U$, not a single scalar field. Furthermore, a ``white signal'' with constant $C_{\ell}^{EE}$ does not correspond to uncorrelated pixels in $Q$ and $U$ but instead produces short-range pixel correlations as a geometrical consequence of the spin-2 field. We assume that we can nonetheless derive near-optimal pixel weights using a scalar field approximation in which the signal variance is derived from a fiducial EE theory following Equation~\ref{eqn:weights}, with $C_{\ell}^{BB}$ neglected, and with the noise variance replaced by a scalar polarization noise proxy,
\be
V_{\textrm{noise},p}^{XX}\equiv\frac{1}{2}\left[V_{QQ,p}^{XX}+V_{UU,p}^{XX}\right].
\ee
 
 We heuristically account for the non-white noise through multiplying $V_{\textrm{noise},p}$ by the corresponding non-white template\footnote{Note that our $r_{\ell}$ corresponds to the square root of the quantity $r_{\ell_1,\ell_2}$ defined in Equation~C.24 of \cite{planck2014-a13} when $\ell_1$ is set equal to $\ell_2$.}, $r_{\ell}$, summed over the group multipoles, as, for example,
\be
V^{XX}_{\textrm{noise},p}\to V^{XX}_{\textrm{noise},p}\frac{\sum_{\ell\in g}(2\ell+1)r^X_{\ell}}{\sum_{\ell\in g}(2\ell+1)}.
\ee
 We then seek to minimize this variance for the HM1$\times$HM2 cross-spectrum at each band. We parameterize the weight as
\be
w^X_{g,p}=w^{\textrm{Planck},X}_p(V_{\textrm{signal},g}^{XX}+\alpha_g^XV_{\textrm{noise},p}^{XX})^{-1},
\ee
and similarly for $Y$, where $w^{\textrm{Planck},X}$ is the Planck analysis mask (no noise-based weighting), and numerically find the values of $\alpha_g^X$ and $\alpha_g^Y$ that minimize the variance for each group and band. Full implementation details can be found in the code release accompanying this work \citep{addisoncode:2026}.

We explored variations in the procedure to estimate the possible gains from accounting for the Planck $Q$/$U$ pixel noise variance asymmetry and $QU$ noise covariance in the weights, using the fields containing these quantities in the public Planck map files. We found that doing so only led to order percent level further variance reduction relative to uniform, so opted not to include these effects in the weight calculation.

\begin{figure*}
\centering
\includegraphics{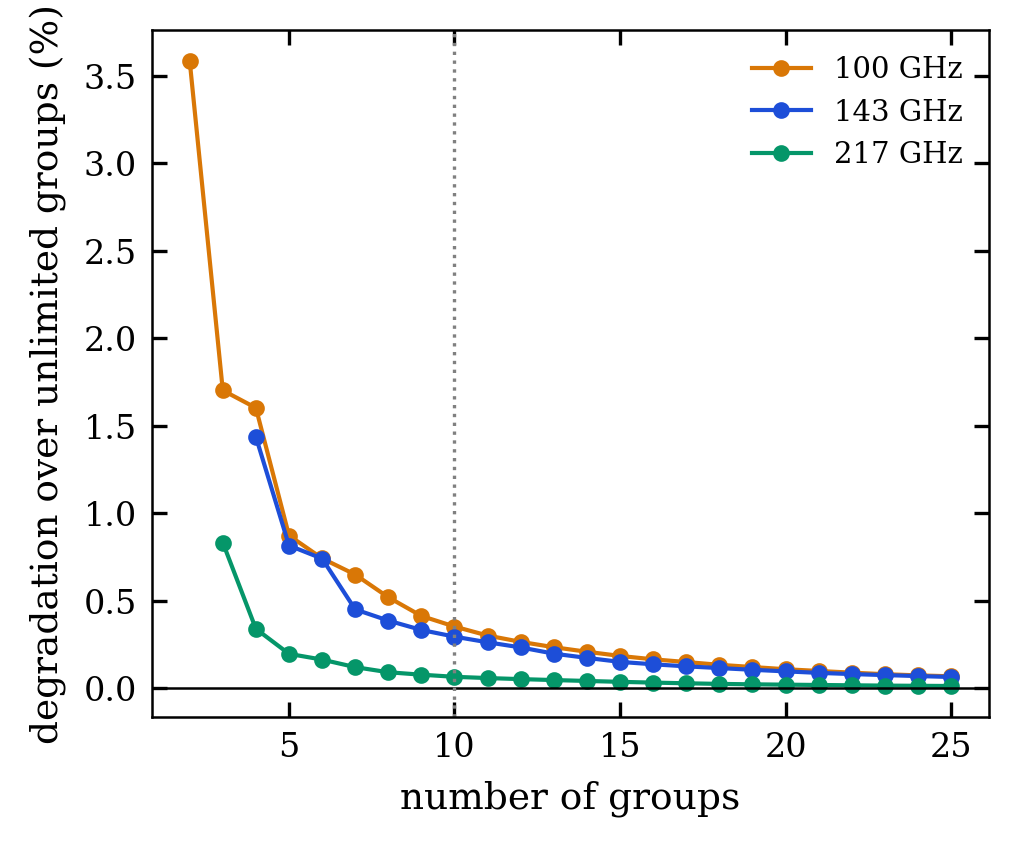}
\caption{There is little benefit from increasing the number of multipole weight groups beyond 10 for the Planck 2018 EE spectra. The plotted quantity is the percent degradation in bandpower variance averaged over the bandpowers in each group, relative to ideal per-bandpower weighting (e.g., 199 groups for 143~GHz), estimated using the no-SHT approximation described in the text. Our exact choice of 10 groups is somewhat arbitrary, with the 217~GHz bandpower variance saturating for fewer groups due to removal of data at $\ell<500$, following the Planck 2018 analysis \citep[Sect.~3.2.4 of][]{planck2016-l05}.}
\label{fig:ngroups}
\end{figure*}

We also investigated the effect of using more than 10 multipole groups per band, but found that the return in bandpower precision would be small given the additional computing cost for the bandpower covariance. Results for this test are shown in Figure~\ref{fig:ngroups}, with full implementation details in the code release \citep{addisoncode:2026}.

\section{Validation with simulations}
\label{app:sims}

\begin{figure*}
\centering
\includegraphics[width=\textwidth]{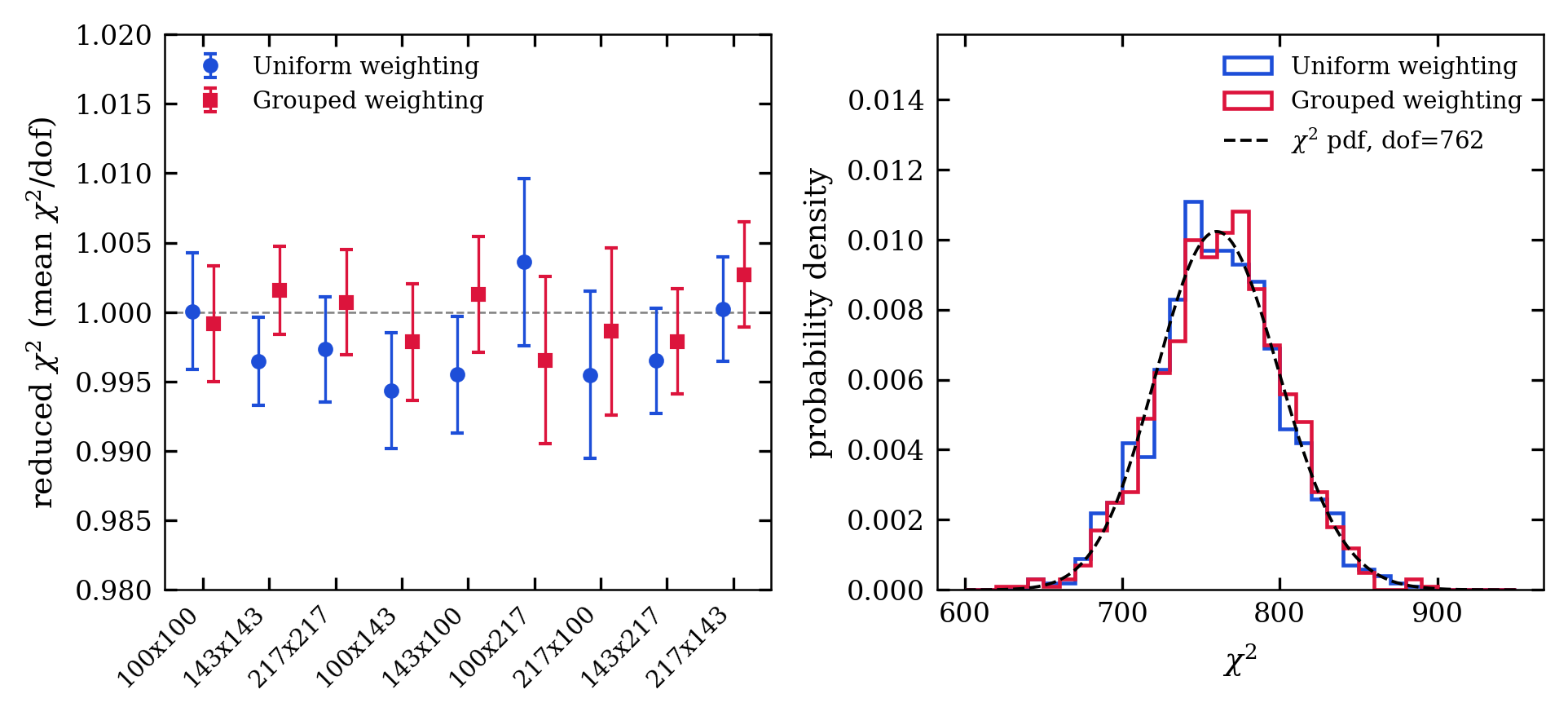}
\caption{Simulations validate the EE power spectrum and covariance matrix estimation for the uniform and grouped pixel weighting schemes. (Left) Mean $\chi^2$ from 1000 simulations for each of the nine EE cross-spectra, with the convention that the HM1 map is listed first and the HM2 map second. The $\chi^2$ is given by $\chi^2=\sum_{bb'}(C_b^{\rm sim}-C_b^{\rm input})C^{-1}_{bb'}(C_{b'}^{\rm sim}-C_{b'}^{\rm input})$. The points are normalized by the number of degrees of freedom (dof; bandpowers) since the spectra use different multipole ranges (Sect.~\ref{sec:planckdata}). The error bars correspond to the expected scatter if the spectra are unbiased and the covariance is correct. Note that the points are not independent because the same simulated signal and noise maps are used. (Right) Distribution of $\chi^2$ across 1000 simulations, concatenating the spectra into the single data vector used in the cosmological likelihood, and with all off-diagonal covariance blocks included.}
\label{fig:sim_chi2}
\end{figure*}

We used 1000 simulated signal-plus-noise Stokes $Q$/$U$ HM maps for the 100, 143, and 217~GHz Planck bands to check our power spectrum estimation pipeline and approximations used in the covariance matrix. Statistically isotropic dust-like signal was added using the power-law dust spectra assumed in the Planck EE likelihood (see Sect.~\ref{sec:dust}). Non-white noise was simulated such that the heuristic correction made in the covariance calculation is accurate (Sect.~\ref{sec:cov}). For each realization we computed the nine HM1$\times$HM2 EE power spectra using both uniform and grouped weighting, as for the real Planck data, and performed a series of $\chi^2$ tests against the known input model. We show results for these tests for the nine spectra individually, and the concatenated data vector used in the cosmological likelihood, in Figure~\ref{fig:sim_chi2}. The main result is that the expected $\chi^2$ distribution is well recovered for both weighting schemes, with no significant tails to lower or higher values.

\begin{figure*}
\centering
\includegraphics[width=\textwidth]{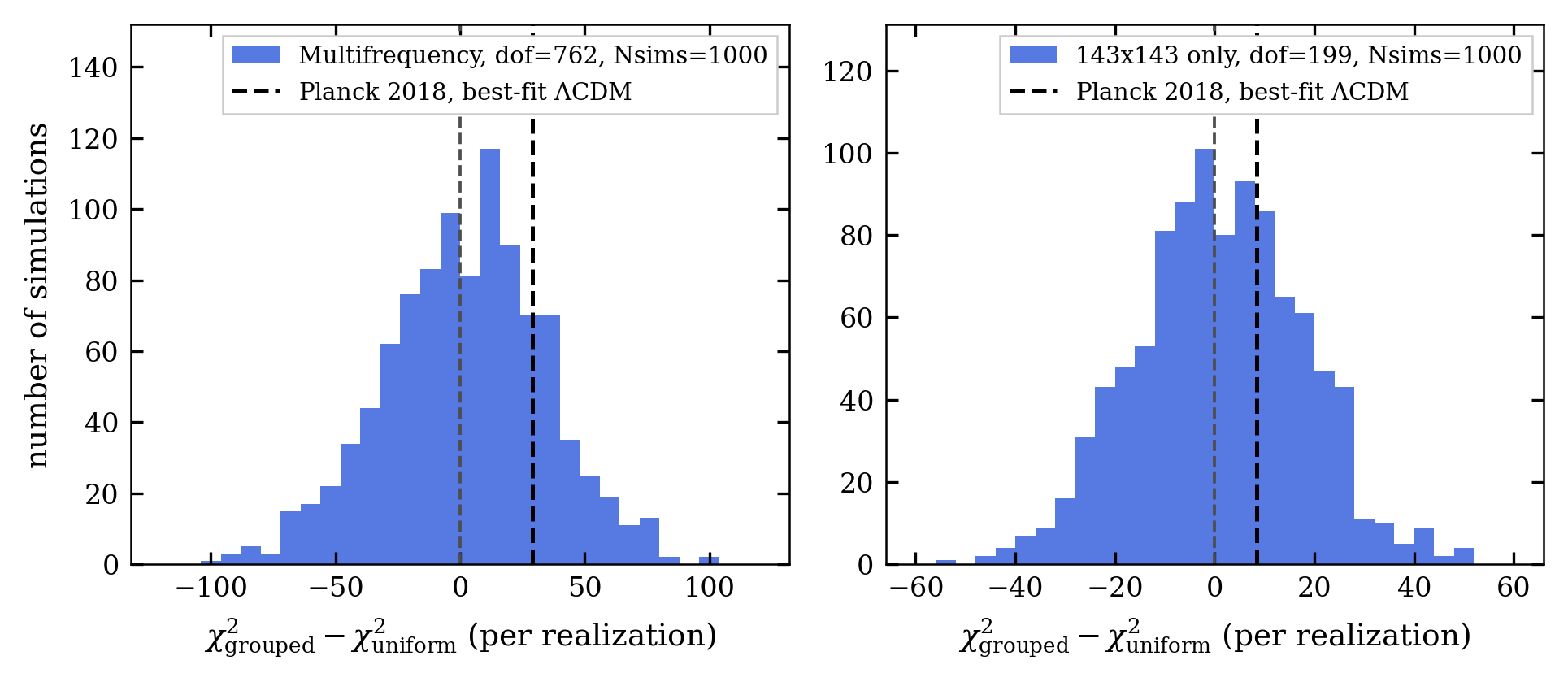}
\caption{Distributions of $\chi^2$ difference between grouped and uniform-weight analyses of the same simulated sky maps indicate that the differences seen in the data fits are consistent with statistical fluctuations. For the simulations, the $\chi^2$ is given by $\chi^2=\sum_{bb'}(C_b^{\rm sim}-C_b^{\rm input})C^{-1}_{bb'}(C_{b'}^{\rm sim}-C_{b'}^{\rm input})$ for each weight scheme. The simulated signal and noise maps are the same for each realization, so the difference arises solely from the pixel weighting change. For the real data, we do not know the correct (input) model, so the results show the $\chi^2$ difference from the best-fit \lcdm\ model for each weighting scheme (Table~\ref{tab:lcdm}). While not the exact same test, the comparison shows that the higher $\chi^2$ values obtained for the grouped weighting are within the spread expected, and should not be interpreted as indicating that the grouped weighting is disfavored over the uniform.}
\label{fig:sim_chi2diff}
\end{figure*}

After finding that the best-fit \lcdm\ $\chi^2$ is higher for the grouped weighting by around 30 compared to the uniform weighting (Sect.~\ref{sec:resultslcdmchi2}, Table~\ref{tab:lcdm}), we checked whether this result is consistent with statistical fluctuations arising from different weighting of the same data. The results are shown in Figure~\ref{fig:sim_chi2diff}. Despite using the same signal and noise realization, the grouped weighting scheme is sufficiently different from uniform that shifts in $\chi^2$ even by $\pm50$ are not particularly uncommon. We therefore do not take the higher $\chi^2$ for the grouped-weight spectra measured on the Planck maps as indicating any problem in the analysis. Note that the test applied to the simulations and data is not identical here, because we did not refit the model to each realization, but instead evaluated the $\chi^2$ at the known input.

\end{document}